\documentclass[referee]{raa}            

\usepackage{graphicx,times}             
\usepackage{natbib}
\usepackage{amssymb,amsmath}
\bibpunct{(}{)}{;}{a}{}{,}

\def\gsim{\lower.4ex\hbox{$\;\buildrel >\over{\scriptstyle\sim}\;$}}
\def\lsim{\lower.4ex\hbox{$\;\buildrel <\over{\scriptstyle\sim}\;$}}

\usepackage[pagebackref=true]{hyperref}
\hypersetup{colorlinks = true, linkcolor=red, citecolor=blue, filecolor=cyan, urlcolor=magenta}

\begin{document}

  \title{Limitations on Solar Cycle Predictability Inferred from Dynamo Modelling}

   \volnopage{Vol.0 (202x) No.0, 000--000}      
   \setcounter{page}{1}          

   \author{
   Leonid Kitchatinov
   }
   \institute{
   Institute of Solar-Terrestrial Physics SB RAS, Lermontov Str. 126A, Irkutsk, 664033, Russia; {\it kit@iszf.irk.ru}\\
\vs\no
   {\small Received 202x month day; accepted 202x month day}}

\abstract{
The polar field precursor (PFP) method for solar cycle forecasting is related to the physics employed in solar dynamo theory. This method gave promising results for former solar cycles but underestimated the amplitude of the current 25th cycle considerably. This paper attempts quantitative estimations of expected deviations from the PFP method predictions using a previously developed dynamo model for solar cycle variability. Computations of about 10000 dynamo cycles show a close correlation between the polar field strength at the cycles' minima and the toroidal field amplitude in the following cycles, similar to the correlation used in the PFP method. The amplitudes of individual computed cycles deviate from the linear correlation line due to random fluctuations in the alpha-effect. The distribution function of the deviations is asymmetric: it permits larger deviations in the positive direction compared to the negative deviations. The mean deviations increase with decreasing cycle amplitude. Comparison with observations shows that the relative deviation ($\sim$25\%) in the 25th solar cycle amplitude in sunspot number from its PFP-based prediction has, according to the dynamo modelling, too low a probability ($\simeq 0.02$) to be considered compatible with the model. The relative deviation in the observed spot area ($\sim$15\%) is, however, within expectations from the dynamo model for weak activity cycles. The magnetic-flux-related spot area seems to be a more appropriate solar activity index for solar cycle predictions than the spot number.
\keywords{dynamo --- Sun: activity --- sunspots}}
   \authorrunning{L.\,L.~Kitchatinov}            
   \titlerunning{
   Limitations on solar cycle predictability
   }

   \maketitle

\section{Introduction}\label{introduction}
At the beginnings of recent solar cycles, hundreds of predictions for the cycles' amplitudes have been published. Ideas and methods of solar cycle prediction are summarised in recent reviews \citep{Pet20,Nan21,Bhowmic_EA_23,Karak_26}.
The high activity in solar cycle prediction is probably explained by its relation to the important problem of cosmic climate. Correct predictions would also imply a correct understanding of the underlying physics. The wide spread in predicted cycle amplitudes shows that a consensus about the most reliable prediction method has not yet been achieved.

Nevertheless, a certain optimism has been expressed in all the afore-quoted reviews about the so-called polar field precursor (PFP) method, which is based on the physics of the solar dynamo mechanism. \citet{Sea78} were probably the first to note that the poloidal (polar) field at solar minima can be a good precursor for the strength of the following maxima. This is because, among the two basic effects of the solar dynamo---the $\alpha$- and $\Omega$-effects---the latter effect of toroidal field production by differential rotation does not include any considerable randomness or irregular variations. The $\Omega$-effect can therefore be expected to establish a functional relation between the maximum poloidal field at solar minima and the maximum toroidal field responsible for sunspot activity in the following solar cycles. Also, the strongly fluctuating $\alpha$-effect is weak at solar minima and cannot affect the poloidal field substantially shortly afterwards.

Later on, the idea and method of PFP were advanced by many authors \citep[see][and references therein]{Karak_26}.
\citet{HU16} confirmed a tight correlation between cycle amplitude and observed polar field strength or its proxies. \citet{Choudhuri_EA_07} predicted the amplitude of solar cycle 24 very close to its observed value. This increased the credibility of the PFP method. The onset of the solar cycle 25 maximum brought, however, some disappointment.
The cycle turned out to be stronger than predicted \citep{Obridko_EA_25}.

The failure of a prediction method based on concepts of solar dynamo theory motivates a more quantitative analysis of expectations from the theory than the qualitative imagination used so far. This paper attempts such an analysis based on the dynamo model for variability of solar activity cycles \citep{KMN18Cycle_variability}. The statistics of 10000 dynamo cycles computed with the model confirm a tight correlation between the toroidal field amplitude in individual cycles and the polar field strength at the cycles' beginnings. But this is a statistical correlation, not a deterministic functional relation. The statistics of deviations from the linear correlation are analyzed to evaluate the deviations expected from the dynamo modeling. The expectation is then compared with solar cycle 25 predictions by the PFP method.
\section{Dynamo model for cycle variability}\label{dynmodel}
\subsection{Model design}\label{design}
All equations and assumptions of our dynamo model are given in former publications by \citet{Kit_Nep_17AL} and \citet{KMN18Cycle_variability}.
We, therefore, do not repeat all the details in this paper but merely recall the essentials of the model design.

The axially symmetric 2D model describes the dynamics of the mean magnetic field in a spherical shell of a stellar convection zone. The meridional flow and differential rotation used in the dynamo model are taken from the mean-field hydrodynamical model of \citet{Kit_Ole_11DR}. The hydrodynamical model reproduces the seismologically detected solar meridional flow \citep{Rajaguru_Antia15,Gizon_EA_20Single_cell} and differential rotation \citep{Schou_EA_98Helioseismic_DR} rather closely. The turbulent diffusivity profile of the model is not prescribed but computed from the entropy gradient, the entropy profile being a by-product of the hydrodynamical differential rotation model.

An important ingredient of the dynamo model is diamagnetic pumping. The downward pumping is important for the performance of solar dynamo models \citep{KKT06,Guerrero_GDP_08}. The pumping concentrates magnetic fields in the near-bottom region of the convection zone, where diffusion is small. This permits a reasonable duration of magnetic cycles and magnetic field strengths to be reproduced.

\begin{figure}[htb]
\centering
\includegraphics[width= 12 truecm]{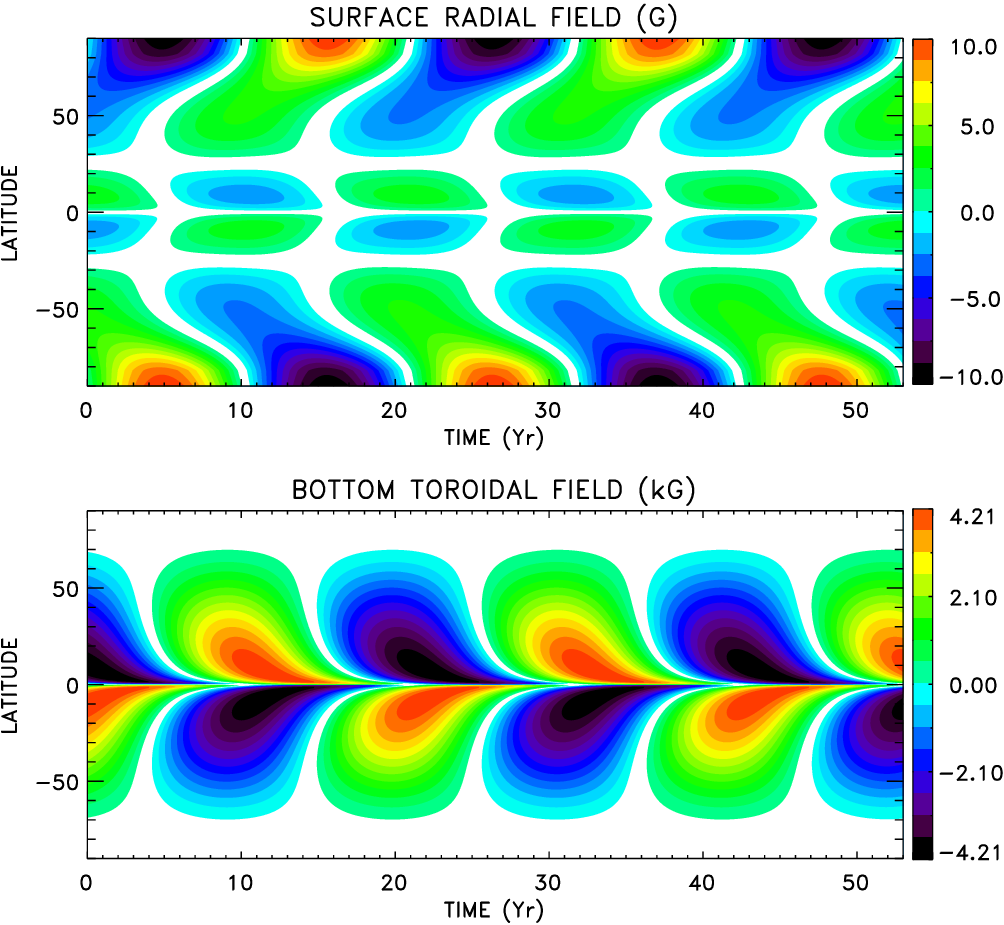}
   \caption{Time-latitude diagram of the surface radial field (top panel) and the bottom toroidal field (bottom panel) in the model with a regular time-independent $\alpha$-effect.}
\label{f1}
\end{figure}

The $\alpha$-effect of our model corresponds to the Babcock-Leighton (BL) mechanism. It is nonlocal in radius and describes the generation of the poloidal field near the surface from the toroidal field of the base of the onvection zone. The amplitude $\alpha_0 = 0.175$\,m\,s$^{-1}$ of the alpha-effect in the computations of this paper exceeds by about 10\% its threshold value ($0.158$\,m\,s$^{-1}$) for the onset of the dynamo. This value of supercriticality is motivated by the fact that the solar rotation rate exceeds by nearly 10\% the value at which G2 stars transit to the low-activity regime \citep{MvS17}. This transition is interpreted as the marginal state of large-scale stellar dynamos \citep{CS17}.
The slightly supercritical dynamo is stabilized by the algebraic $\alpha$-quenching: $\alpha \propto (1 + (B/B_0)^2)^{-1}$, where $B_0 = 10$\,kG and $B$ is the toroidal field at the bottom of the convection zone, to which the BL-type $\alpha$-effect of the model is proportional. The algebraic quenching is the only nonlinearity in the model.
When the $\alpha$-effect is constant with time, the model produces strictly periodic cycles shown in Fig.\,\ref{f1}.

\begin{figure}[htb]
\centering
\includegraphics[width= 12 truecm]{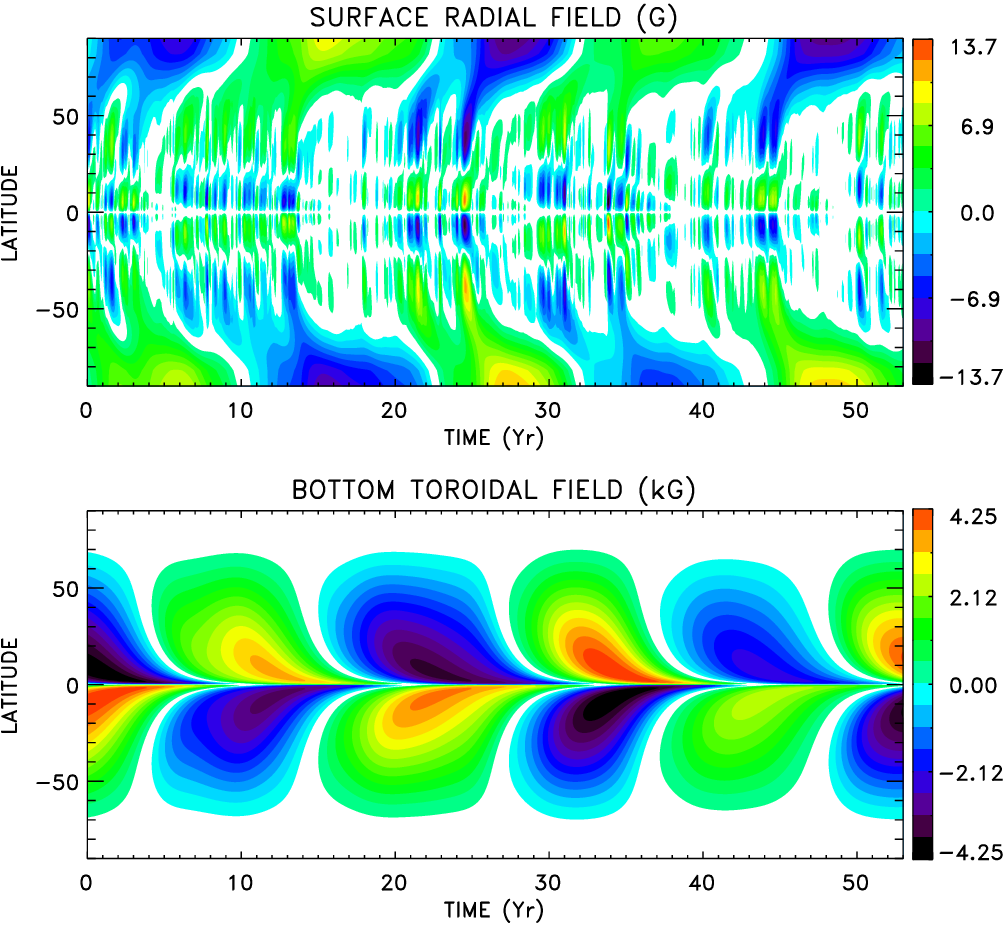}
   \caption{Characteristic example of a time-latitude diagram in the model for cycle variability used in the computations of this paper.}
\label{f2}
\end{figure}

The BL mechanism is, however, not steady but highly fluctuating.
The BL-type $\alpha$-effect is related to the tilts of bipolar magnetic regions relative to the line of latitude \citep{Babcock_61}. The distribution of the tilt angles on the Sun is broad. The half-width of the distribution is larger than the mean tilt value \citep[see, e.g., fig.\,1 in][]{JCS14}. Another reason for strong fluctuations in the BL mechanism is that the number of bipolar spot groups simultaneously present on the Sun is not large. The number is of order 10 even during maximum activity epochs. Under these conditions, even a single large active region can affect the strength of an activity cycle \citep{JCS15,Nagy_EA_19Rogue_AR}. Due to their relatively large value, fluctuations in the $\alpha$-effect are believed to be the main reason for variability in the solar \citep{Mea_Mouner_08,Usoskin_EA_09,Passos_ea_14,CS17,Kit_Khlystova_21} and stellar \citep{Vashishth_EA_21, Vashishth_EA_23} activity cycles.

Fluctuations are included in our model by modifying the $\alpha$-effect as follows,
\begin{equation}
    \alpha \rightarrow \alpha (1 + \sigma S(t) )\ ,
    \label{modalpha}
\end{equation}
where $\sigma$ is the relative amplitude of the fluctuations and $S(t)$ is a random function of time with {\sl rms} amplitude equal to one, $\langle S^2(t)\rangle = 1$. The amplitude of fluctuations, $\sigma = 2.7$, was estimated by \citet{Olemskoy_EA_13ARep} from sunspot data, and the correlation time of the function $S(t)$ has been inferred \citep{KMN18Cycle_variability} from the observed distribution of sunspot cycle durations to be about the solar rotation period, $\tau_{\rm corr} = 25.4$\,days.

A characteristic fragment of the time-latitude diagram computed with the so-designed cycle variability model is shown in Fig.\,\ref{f2}. The surface radial field in this figure changes sign intermittently on a time scale of $\tau_{\rm corr}$ at low latitudes. This is a result of $\alpha$ fluctuations with an amplitude exceeding its mean value. As the radial field is transported poleward by meridional flow and turbulent diffusion, its variations are smoothed out and the polar field varies smoothly. This is similar to what is observed on the Sun \citep{Mordvinov_Ind_20,Mordvinov_Ind_22}. The toroidal field pattern in Fig.\,\ref{f2} is also smooth. This simplifies the recording of magnetic field amplitudes in the simulated cycles. We identify the instants of toroidal field reversals at 15$^\circ$ latitude as the simulated cycle minima and define the cycle amplitude as the maximum strength of the toroidal field at this latitude within a cycle.

If the solar cycles were strictly periodic like they are in Fig.\,\ref{f1}, the cycle prediction problem would not exist. 
The sole source of the cycle variability in our model (Fig.\,\ref{f2}) are random and therefore unpredictable fluctuations in the $\alpha$-effect.
It is remarkable that the prediction problem can emerge from the presence of unpredictable factors in the dynamo mechanism.

\subsection{Model results}\label{results}
\begin{figure}[htb]
\centering
\includegraphics[width= 12 truecm]{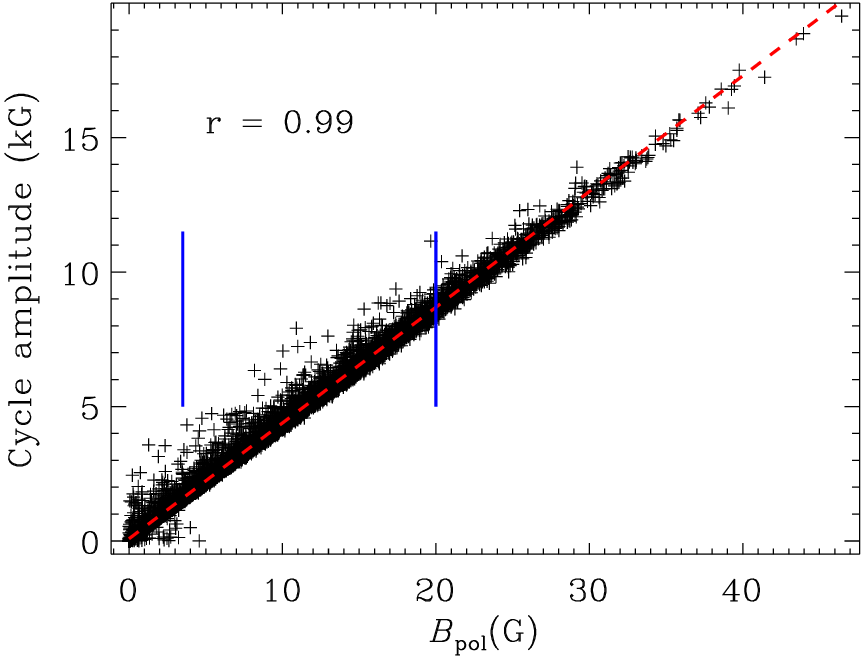}
   \caption{Scatter plot of cycle amplitude as a function of the polar field strength in the preceding minima. The linear correlation line is shown dashed. The correlation coefficient value is given in the plot. The vertical full lines indicate the range where deviations from the linear regression are analysed.}
\label{f3}
\end{figure}

The statistics of 10000 magnetic cycles were computed with the dynamo model. A scatter plot of the cycle amplitude as a function of the
absolute value of the 
polar field strength 
$B_{\rm pol} = |B_r|$ 
at the preceding cycle minima 
is shown in Fig.\,\ref{f3}. A close correlation between the amplitude and $B_{\rm pol}$ is evident. But this is a correlation, not a functional relation. There is a scatter around the linear regression (dashed) line
\begin{equation}
  \langle A\rangle = 0.43 B_{\rm pol} + 0.084\ {\rm kG}
  \label{regression}
\end{equation}
in the plot.

We proceed by estimating deviations from the linear regression. The estimations are done for the cycles with $B_{\rm pol}$ values between 3 and 20\,G. This range is indicated by vertical lines in Fig.\,\ref{f3}. Cycles below this range correspond to grand minima, and cycles above this range - to grand maxima. The grand phenomena probably have special regimes of dynamo \citep{Usoskin_EA_14}. The restriction to \lq normal\rq\ cycles of this range reduces the statistics of our estimation but not much. More than 70\% of the computed cycles are within the estimation range.

\begin{figure}[htb]
\includegraphics[height=7truecm]{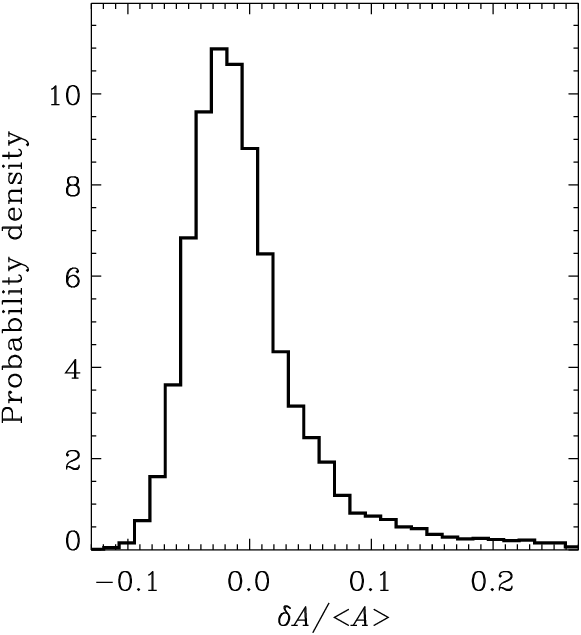}
\hspace{1truecm}
\includegraphics[height=7truecm]{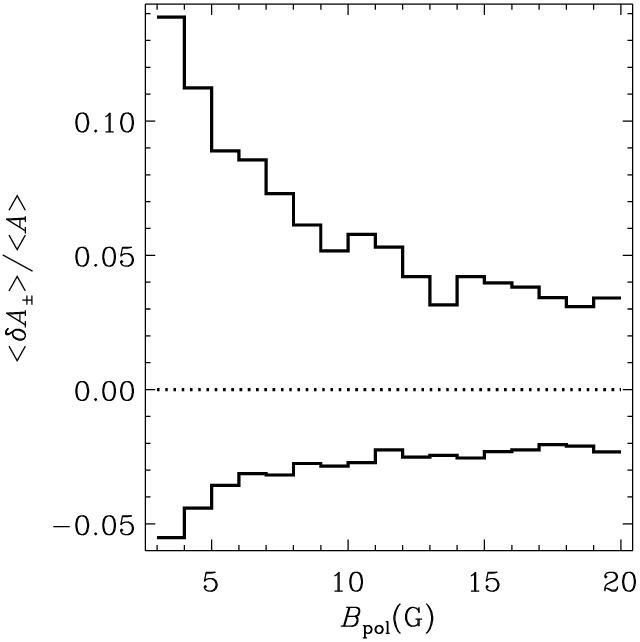}
   \caption{{\sl Left}: Distribution function of the relative deviation of the computed cycle amplitudes of Eq.\,(\ref{relative}). {\sl Right}: Averaged positive and negative deviations of the relative cycle amplitude as a function of $B_{\rm pol}$ in the minima preceding the cycles.}
\label{f4}
\end{figure}

Figure\,\ref{f4} shows the distribution function of the relative deviation
\begin{equation}
    \frac{\delta A}{\langle A\rangle} = \frac{A}{\langle A\rangle} - 1
    \label{relative}
\end{equation}
in the computed cycle amplitudes from the linear regression of Eq.\,(\ref{regression}). The distribution is asymmetric. Its tail in the positive direction is longer than in the negative one. This feature can also be expected from Fig.\,\ref{f3}, where many cycles are shifted upward from the linear regression line much more than the typical downward shift.
This is probably because fluctuations in the $\alpha$-effect strengthen dynamos. \citet{Kraichnan_76} found that the statistical effect of $\alpha$-fluctuations is to decrease the turbulent diffusion, thus increasing the effective dynamo number. Even fluctuating $\alpha$ with zero mean can produce dynamos \citep{Mitra_Brandenburg_12}.

The mean deviation is, however, almost zero, $\langle \delta A /\langle A\rangle\rangle = 0.0054$. This is because the rules for constructing the linear regression are based on minimizing the mean deviation. We therefore average positive and negative deviations separately. The averaged values are shown as functions of $B_{\rm pol}$ in the right panel of Fig.\,\ref{f4}. The relative deviations in this plot increase with decreasing $B_{\rm pol}$, and positive deviations of 5--15\% are typical of weak cycles.
\section{Comparison with observations}\label{comparison}
We now compare the deviation of the solar cycle 25 amplitude from its value expected from the PFP method with the deviations in our dynamo model. Only data for cycles 21 to 25, for which direct observations of the polar magnetic fields are available, are used in the comparison.
The observed values of polar field near minima of these cycles are taken from \citet{Svalgaard_20}, where the values are denoted as dipole moment (DM). These are absolute values of the time-averaged difference in the line-of-site field components between northern and southern polar cups \citep[see][for details]{Svalgaard_EA_05}. The version of DM defined as three-year averaging prior to the cycle minima \citep[Table 1 in][]{Svalgaard_20} is used in what follows. These DMs are systematically smaller than $B_{\rm pol}$ of our dynamo model. The difference can be explained by the measured line-of-sight field being smaller than the predominantly {\bf radial} mean field in the polar cups \citep{Svalgaard_EA_78,Shuhong_EA_Hinode_24}.

\begin{figure}[htb]
\includegraphics[height=5.4truecm]{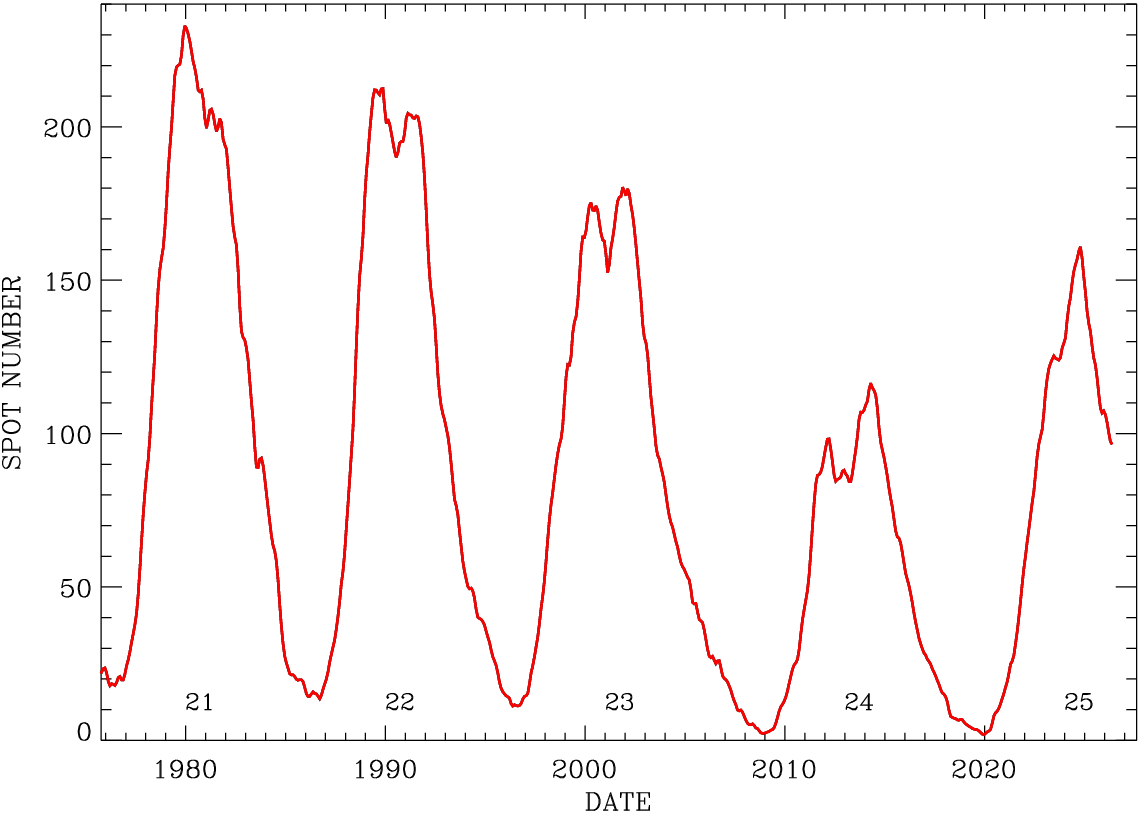}
\hspace{0.5truecm}
\includegraphics[height=5.4truecm]{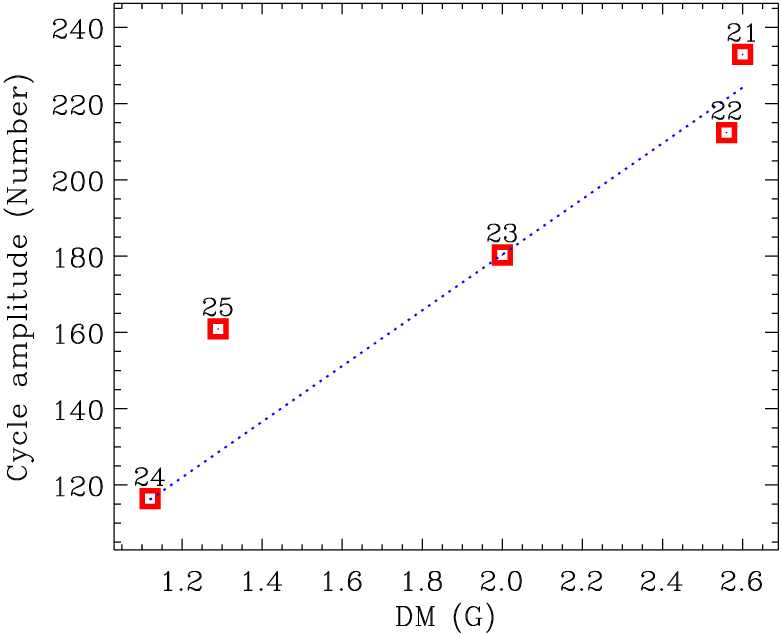}
   \caption{{\sl Left}: Profile of the 13-month running mean sunspot number for solar cycles 21--25. {\sl Right}: Solar cycle positions on the DM--cycle amplitude diagram. The dashed line shows the linear regression used in the PFP method. The line is estimated for cycles 21 to 24.}
\label{f5}
\end{figure}

Predictions of cycle amplitudes traditionally refer to the monthly mean sunspot number smoothed over a time range of the order of one year \citep[cf., e.g.,][]{Hathaway_15}. We use the monthly mean international sunspot number (version 2.0)\footnote{\url{http://www.wdcb.ru/stp/solar/sunspots.html}.} for the estimations. The left panel of Fig.\,\ref{f5} shows the sunspot number profile smoothed with the traditional 13-month running mean. The right panel of this Figure shows the positions of cycles 21 to 25 on the DM--cycle amplitude diagram. The linear regression line in this panel is produced for cycles 21 to 24. The deviation of the 25th cycle from this line can be compared with our dynamo model. The relative deviation, $\delta A_{25}\langle A\rangle^{-1} = 0.25$, is much larger than can be expected from the dynamo model. The probability of a relative deviation $\geq 0.25$ for the distribution function of Fig.\,\ref{f4} is less than 2\%.

\begin{figure}[htb]
\includegraphics[height=5.4truecm]{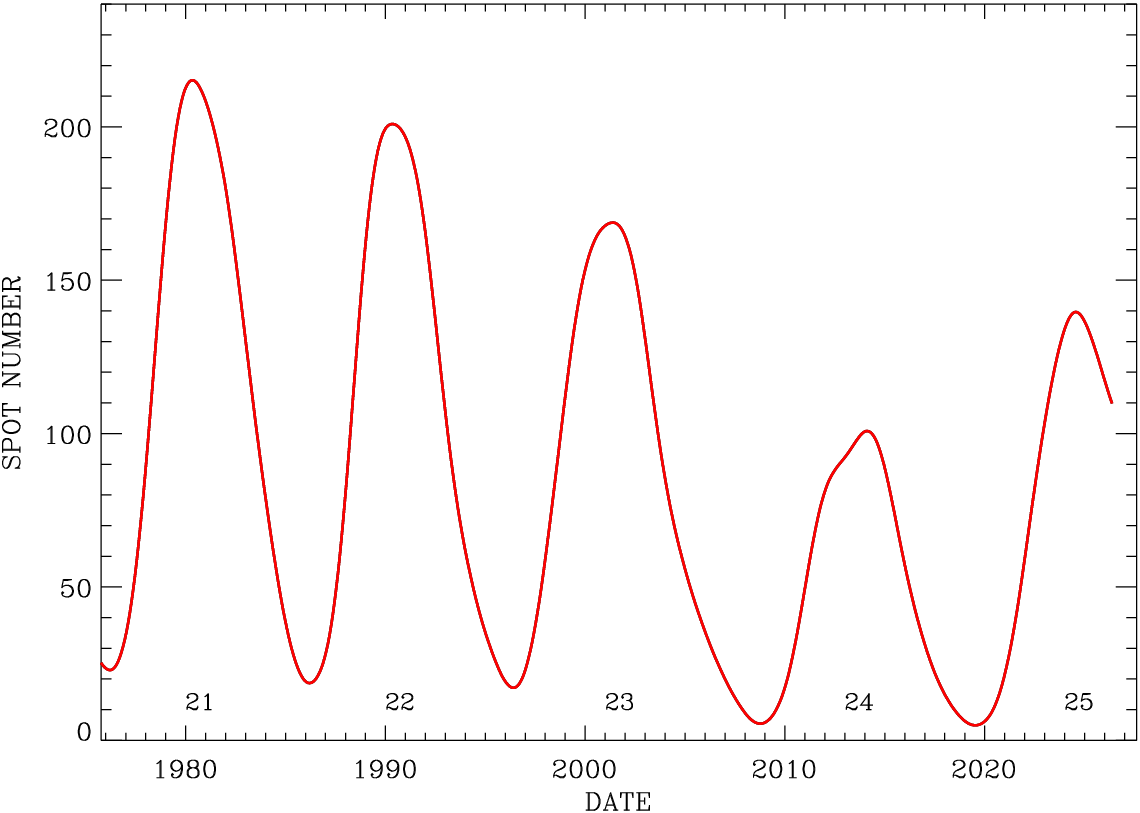}
\hspace{0.5truecm}
\includegraphics[height=5.4truecm]{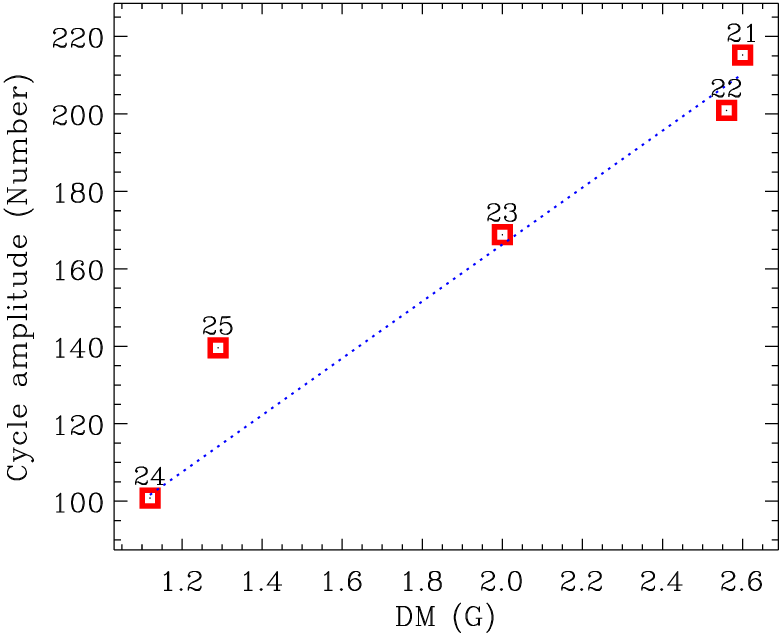}
   \caption{{\sl Left}: Profile of the sunspot number for solar cycles 21--25 smoothed with a 24-month FWHM Gaussian filter. {\sl Right}: Corresponding solar cycle positions on the DM--cycle amplitude diagram. The dashed line shows the linear regression estimated for cycles 21 to 24.}
\label{f6}
\end{figure}

Looking for reasons for such a strong deviation, it may be noted that irregular variations in the spot number are not smoothed out fully by the 13-month running mean. This is clearly indicated by the wiggling near the cycle maxima seen in the left panel of Fig.\,\ref{f5}. The running mean produces its own artificial high-frequency oscillations. Smoothing with a Gaussian filter is preferable \citep{Hathaway_15}. Smoothing with a Gaussian filter of 12 months full width at half-maximum (FWHM) does indeed produce a smoother time dependence compared to Fig.\,\ref{f5}, but some wiggling near the cycle maxima remains, and the relative deviation of the 25th cycle amplitude reduces little, to $\delta A_{25}\langle A\rangle^{-1} = 0.24$. It may be further noted that smoothing the polar field over less than two years leaves fluctuations in DM that are not appropriate for the PFP method \citep{Svalgaard_EA_05, Svalgaard_20}. The same may be true of the sunspot number. The sunspot number smoothed with the 24-month FWHM Gaussian filter, together with the corresponding DM--cycle amplitude correlation, is shown in Fig.\,\ref{f6}. The sunspot number profile is now smooth. The deviation of the cycle 25 amplitude from the linear regression of the PFP method, $\delta A_{25}\langle A\rangle^{-1} = 0.22$, is smaller than in Fig.\,\ref{f5} but still too large to be comparable with expectations from the dynamo model. We have to conclude that our dynamo model does not agree with the observed deviation of the solar cycle 25 amplitude in spot number from its predicted value.

\begin{figure}[htb]
\includegraphics[height=5.4truecm]{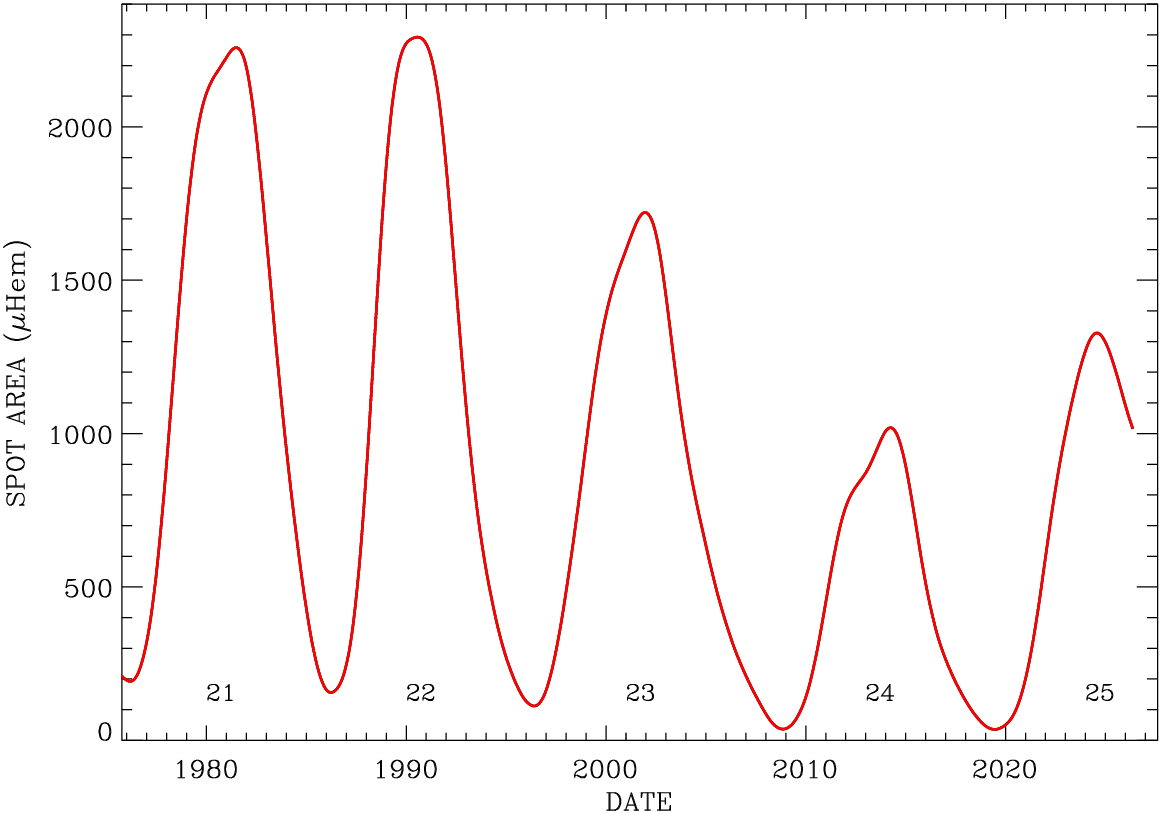}
\hspace{0.5truecm}
\includegraphics[height=5.4truecm]{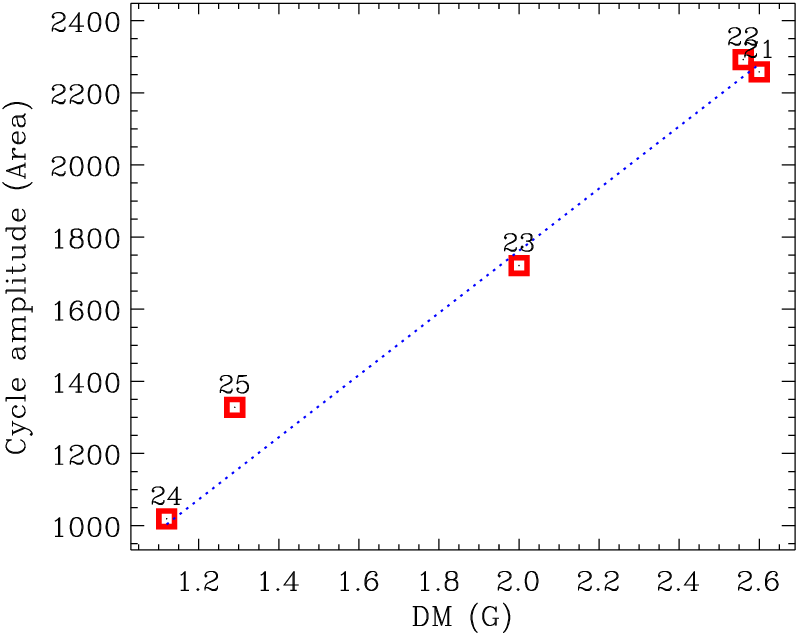}
   \caption{{\sl Left}: Profile of the sunspot area (in millionths of a solar hemisphere) for solar cycles 21--25 smoothed with a 24-month FWHM Gaussian filter. {\sl Right}: Solar cycle positions on the DM--cycle amplitude diagram. The dashed line shows the linear regression estimated for cycles 21 to 24.}
\label{f7}
\end{figure}

However, a possible reason for the disagreement may be that the model is formulated for magnetic fields, and the relation of spot {\sl number} to magnetic fields is uncertain. A more physics-relevant index is the spot area, which can be considered a rough measure of the magnetic flux in solar active regions \citep{Tlatov_Pevtsov_14}. To test this possibility, we use the extended Greenwich Observatory data series for sunspot area.\footnote{\url{http://solarcyclescience.com/AR_Database/sunspot_area.txt}.}
The results are shown in Fig.\,\ref{f7}. The relative deviation of the cycle 25 amplitude from the regression line of the PFP method, $\delta A_{25}\langle A\rangle^{-1} = 0.15$, is now close to expectations from our dynamo model for weak solar cycles (Fig.\,\ref{f4}). It may also be noted that solar cycles 21 and 22, having very close DMs at their beginnings, differ in sunspot number amplitude in Fig.\,\ref{f6} more than in sunspot area of Fig.\,\ref{f7}.
\section{Discussion and conclusion}\label{conclusion}
The PFP method for solar cycle prediction has the mechanism of poloidal field conversion into toroidal field by differential rotation as its base. Smallness of variations in the differential rotation imply a possibility of a functional relation between the maximum poloidal field strength at solar minima and the amplitude of the toroidal field responsible for sunspot activity in the following solar maxima. Also, the highly fluctuating $\alpha$-effect is weak at solar minima due to the weakness of the toroidal field and can be hoped not to disturb the functional relation much. Whether this hope can be true depends on how soon after solar minima the fluctuating $\alpha$-effect can affect sunspot activity.

Judging from the slopes in time-latitude patterns of theoretical (Figs.\,\ref{f1}, \ref{f2}) or observational \citep{Mordvinov_EA_16,Mordvinov_Ind_22} surface field diagrams, the field needs from 4 to 6 years to reach the poles from the mid-latitude sites of its generation by the BL mechanism. This is too slow to affect the sunspot cycle amplitude. It is, however, not the polar field from which the mid-latitude toroidal field is produced. The near-surface poloidal field can be transmitted by turbulent diffusion \citep{JCC_Prediction_07} and downward pumping \citep{Kit_Ole_12Dyn} to the base of the convection zone on a time scale of about one year. The fluctuating $\alpha$-effect can thus disturb the toroidal field production already in the ascending phase of a solar cycle, thereby turning the functional relation between poloidal and toroidal fields into a statistical one. This is the reason for the scatter in the positions of the computed magnetic cycles in Fig.\,\ref{f3}.

The performance of the PFP method depends on which solar activity index---number or area of spots---is used for estimating cycle amplitudes. Area data show smaller deviations from the linear regression of the PFP method. Sunspot number and area data are closely correlated \citep{Hathaway_15}. The correlation, however, differs between the ascending and descending phases of solar cycles, so that the dates and relative amplitudes of solar maxima also differ between spot area and number data \citep{Kit_Waldmeier_26}. Anyway, the magnetic-flux-related sunspot area is a more natural representative of the toroidal field in the PFP method of solar cycle prediction than the Wolf number.

Our main conclusions can be formulated as follows:
\begin{itemize}
\item{Fluctuations in the BL-type alpha-effect produce irregular variations in the solar dynamo, inducing unavoidable deviations from solar cycle amplitudes predicted with the PFP method.}
\item{Dynamo modelling of solar cycle variability predicts a strong asymmetry in the deviation statistics, with mean positive deviations being larger in absolute value than negative deviations. The mean deviations increase with decreasing cycle amplitude.}
\item{The amplitude of solar cycle 25 in sunspot area exceeds the prediction of the PFP method by about 15\%. The positive 15\% deviation is comparable with expectations from dynamo modelling for weak cycles.}
\end{itemize}
\begin{acknowledgements}
This work was financially supported by the Ministry of Science and Higher Education of the Russian Federation.
\end{acknowledgements}
\bibliographystyle{raa}
\bibliography{Kitbib}
\label{lastpage}
\end{document}